\documentclass[aps,prd,twocolumn,superscriptaddress,footinbib,longbibliography]{revtex4-2}
\usepackage{tikz}
\usepackage{amsmath,amssymb,bm}
\usepackage{graphicx}
\usepackage[colorlinks=true,linkcolor=blue!50!black,citecolor=blue!50!black,urlcolor=blue!50!black]{hyperref}
\usepackage{cleveref}
\usepackage{xcolor}

\crefname{equation}{Eq.}{Eqs.}

\def\Ord{\mathcal{O}}

\providecommand{\PNreach}{p^7}   
\providecommand{\PNreachText}{6PN}   

\newcommand{\hdelta}{\hat{\delta}}
\newcommand{\cO}{\mathcal{O}}
\newcommand{\waveform}{\mathcal{W}}
\newcommand{\waveformfreq}{\widetilde{\waveform}}

\makeatletter
\newcommand{\smallbullet}{} 
\DeclareRobustCommand\smallbullet{%
  \mathord{\mathpalette\smallbullet@{0.8}}%
}
\newcommand{\smallbullet@}[2]{%
  \vcenter{\hbox{\scalebox{#2}{$\m@th#1\bullet$}}}%
}
\makeatother

\date{\today}

\begin{document}

\title{Scattering gravitational waveform at \texorpdfstring{$G^4$}{G4} order in the small-velocity expansion}
\author{Giacomo Brunello}
\affiliation{Scuola Normale Superiore, Piazza dei Cavalieri 7, 56126 Pisa, Italy}
\affiliation{INFN Sezione di Pisa, Largo Pontecorvo 3, 56127 Pisa, Italy}
\author{Stefano De Angelis}
\affiliation{Institut de Physique Théorique, CNRS, CEA, Université Paris-Saclay, F-91191 Gif-sur-Yvette cedex, France}
\author{David A. Kosower}
\affiliation{Institut de Physique Théorique, CNRS, CEA, Université Paris-Saclay, F-91191 Gif-sur-Yvette cedex, France}
\author{Radu Roiban}
\affiliation{Institute for Gravitation and the Cosmos and 
Institute for Computational and Data Sciences,
	University Park, PA 16802, USA}
\author{Fei Teng}
\affiliation{Department of Physics and Center for Field Theory and Particle Physics, Fudan University,
Shanghai 200438, China}

\begin{abstract}
We compute the gravitational waveform from the scattering of two non-spinning
compact bodies at fourth order in Newton's constant, $\mathcal{O}(G^4)$, using
the in--in worldline formalism. We construct the fully relativistic integrand and
integrate it in the small-velocity expansion through relative \PNreachText   ~order, using the method of regions. 
The waveform is a path to finding
the radiated-energy and angular-momentum fluxes and spectra, which we derive through $\mathcal{O}(G^5)$.
For the total energy, our results are equivalent to the state-of-the-art
inclusive-observable calculations.  For fluxes and spectra, our result
provides a new order.  It is the first with corrections to
radiated gravitons interacting with the background.
At overlapping orders, our results agree with the multipolar post-Minkowskian waveform, the nonlinear memory, and known radiated fluxes.
\end{abstract}
\maketitle

\section{Introduction} 

Since the first direct detection of gravitational waves in 2015,
the LIGO--Virgo--KAGRA collaboration has observed over 
300 events~\cite{LIGOScientific:2026sit, LIGOScientific:2026wfs}.
Planned upgrades and future observatories~\cite{Punturo:2010zz,TianQin:2015yph,LISA:2017pwj,Hu:2017mde,Reitze:2019iox,LIGOasharp,ET:2025xjr,LIGO:2026gzb}
promise substantial improvements in sensitivity and frequency coverage over the coming decade. 
The observatories measure the waveform: the asymptotic transverse and traceless radiative field
$f^{\rm TT}_{\mu\nu}=\lim_{r\to\infty} r\,h^{\rm TT}_{\mu\nu}$.
Harnessing their full scientific potential will require precise theoretical waveform templates across a broad range of 
source parameters~\cite{LISA:2017pwj,Reitze:2019iox,ET:2019dnz,Purrer:2019jcp}.

The required accuracy demands that we combine results from numerical relativity and analytic approximation schemes.  
Methods from quantum field theory (QFT), building on effective field theory~\cite{Goldberger:2004jt,Cheung:2018wkq}, have led to remarkable advances~\cite{Buonanno:2022pgc}, which can inform waveform models such as the effective-one-body (EOB) approach~\cite{Buonanno:1998gg,Buonanno:2000ef}.
Analytic methods include non-relativistic or post-Newtonian (PN)
expansions; relativistic post-Minkowskian (PM) expansions;
and the so-called multipolar post-Minkowskian (MPM) and self-force (SF)
expansions; see Refs.~\cite{Foffa:2013qca,Blanchet:2013haa,Porto:2016pyg,Barack:2018yvs,Travaglini:2022uwo,Bjerrum-Bohr:2022blt,Kosower:2022yvp,Cardoso:2026bfr} for reviews.

Scattering encounters of compact bodies offer an ideal laboratory for this effort~\cite{Portilla:1980uz,Bel:1981be,Westpfahl:1985tsl,Damour:2016gwp,Damour:2017zjx,Damour:2020tta}, with well-defined asymptotic states that avoid coordinate and gauge artifacts.
Through multiple methods~\cite{Kosower:2018adc,Bern:2019nnu,Bern:2019crd,Damgaard:2019lfh,Kalin:2020mvi,Mogull:2020sak,Brandhuber:2021kpo,Brandhuber:2021eyq,Bjerrum-Bohr:2021wwt,Jakobsen:2022psy,Kalin:2022hph,DiVecchia:2023frv},
inclusive observables, such as the impulse of the two bodies and the total radiated energy, are known analytically through $\Ord(G^4)$~\cite{Bjerrum-Bohr:2018xdl,Bern:2019nnu,Bern:2019crd,Kalin:2020fhe,Bern:2021dqo,Herrmann:2021lqe,DiVecchia:2021bdo,Herrmann:2021tct,Dlapa:2021npj,Riva:2021vnj,Bern:2021yeh,Dlapa:2021vgp,Dlapa:2022lmu,Jakobsen:2023ndj,Damgaard:2023ttc,Jakobsen:2023hig,Dlapa:2024cje,Bini:2024tft}. They are also known at first SF order through $\Ord(G^5)$~\cite{Driesse:2024xad,Driesse:2024feo}, with results for the conservative dynamics at second SF order~\cite{Bern:2025wyd,Driesse:2026qiz,Dlapa:2026oyq}.
Related amplitude calculations in supergravity include Refs.~\cite{Parra-Martinez:2020dzs,Bern:2024adl,Bern:2025zno}.
These results can be compared with numerical relativity after suitable resummation~\cite{Damour:2022ybd,Rettegno:2023ghr,Long:2025tvk}; related comparisons with SF calculations have been studied in the extreme-mass-ratio limit~\cite{Long:2024ltn,Barack:2026izc}.

Scattering waveforms may also be of observational interest in their own right, 
as hyperbolic encounters and dynamical captures provide potential sources~\cite{Garcia-Bellido:2017qal,Gamba:2021gap} 
within the bands of future observatories.
The waveform also determines the outgoing fluxes of energy, momentum and angular momentum~\cite{Kovacs:1978eu,Bini:2024ijq,Bini:2026vaq}. It supplements the integrated fluxes~\cite{Herrmann:2021tct,Bini:2021gat,Bini:2021qvf,Dlapa:2022lmu,Bini:2022enm,Driesse:2024feo} and provides input for EOB resummation.

Our goal is to push direct waveform calculations to a new order, $\Ord(G^4)$. 
Beyond the static $\Ord(G)$ term, the classic leading order (LO, $\Ord(G^2)$) waveform~\cite{Peters:1970mx,Kovacs:1977uw,Kovacs:1978eu} 
has been rederived with worldline~\cite{Jakobsen:2021smu,Mougiakakos:2021ckm,Riva:2022fru,DeAngelis:2026ymn} and amplitude~\cite{DeAngelis:2023lvf,DeAngelis:2026kew} methods,
and extended to spin and tidal effects~\cite{Jakobsen:2021lvp,Mougiakakos:2022sic,DeAngelis:2023lvf,Brandhuber:2023hhl,Aoude:2023dui}.
Several groups obtained the next-to-leading order (NLO, ${\cal O}(G^3)$) waveform
using the one-loop five-point amplitude and worldline methods~\cite{Brandhuber:2023hhy,Herderschee:2023fxh,Elkhidir:2023dco,Georgoudis:2023lgf,Caron-Huot:2023vxl,Georgoudis:2023ozp,Bohnenblust:2023qmy,Bohnenblust:2025gir}.
Methods for computing scattering waveforms and their Fourier integrals have also been developed~\cite{Brunello:2023fef,Brunello:2024ibk,Brunello:2025cot}, and the NLO waveform has also been integrated analytically~\cite{Brunello:2025eso}. 
The resummed waveform for the scattering of a massless particle
off of a massive one was constructed in Refs.~\cite{Bohnenblust:2026ate, Rosi:2026zjp}, and the resummed energy flux was  discussed in Refs.~\cite{Gruzinov:2014moa,Saavedra:2026ttk}.
With ingredients discussed in Sect.~\ref{sec:results}, 
the prior results of the QFT-based waveform agree with the results of the MPM framework~\cite{Blanchet:1985sp,Blanchet:1986dk,Blanchet:1989ki,Blanchet:1998in,Poujade:2001ie,Bini:2023fiz} through the known 7.5PN order~\cite{Bini:2026vaq}.

At next-to-next-to-leading order (NNLO, ${\cal O}(G^4)$), the five-point amplitude is not yet known in General Relativity, although a partial result is available in special kinematic limits in electrodynamics~\cite{Chen:2026yuc} and in gravity~\cite{Georgoudis:2025vkk,Buccioni:2026eno}.
The MPM waveform at NNLO is 
known through 2PN order~\cite{Bini:2024ijq}, 
and its even-parity quadrupolar and octupolar parts are known through 3.5PN order~\cite{Bini:2026dvn,Bini:2026jwc}.
These results build on high-order MPM moments and 
radiation-reaction terms, including results for bound and hyperbolic motion~\cite{Arun:2007sg,Faye:2012we,Faye:2014fra,Mishra:2015bqa,Cho:2018upo,Marchand:2020fpt,Henry:2021cek,Blanchet:2022vsm,Blanchet:2023bwj,Blanchet:2023sbv,Bini:2025rng,Blanchet:2026suq,Bini:2026suo}.
The NNLO waveform is also known at leading order in the SF limit~\cite{Mano:1996vt,Mano:1996mf,Sasaki:2003xr,Geralico:2026kbm,Geralico:2026efi,Kavanagh:2026ivj}.

In this Letter, we compute the NNLO waveform for nonspinning 
compact bodies using the in--in worldline formalisms of Refs.~\cite{Mogull:2020sak,Jakobsen:2022psy}
and the method of regions~\cite{Beneke:1997zp}, focusing only on the classical contributions.
We construct the full relativistic integrand, and evaluate
the integrals in the PN expansion through \PNreachText.
We also evaluate the radiated energy and angular momentum and the corresponding power and torque spectra, and demonstrate agreement with the literature through the available PN orders. Our conventions are given in Note~\footnote{We use natural units, $c=\hbar=1$, and a mostly-minus signature. 
We expand $g_{\mu\nu}=\eta_{\mu\nu}+\kappa h_{\mu\nu}$ with $\kappa^2=32\pi G$ and raise 
and lower perturbative indices with $\eta_{\mu\nu}$. 
We write $h=h^\mu{}_\mu$, $\bar h_{\mu\nu}=h_{\mu\nu}-\tfrac12\eta_{\mu\nu}h$, and $\hdelta(x)=2\pi\delta(x)$. 
Dots denote proper-time derivatives.}.
\section{Basic setup}
We consider the scattering of two bodies with masses $m_i$ and incoming velocities $v_i^\mu$. It is useful to define the following quantities: the total mass $M=m_1+m_2$, the symmetric mass ratio $\nu=m_1m_2/M^2$, the Lorentz factor $\gamma=v_1\cdot v_2$, and the impact parameter $b^\mu$ orthogonal to the velocities, $b\cdot v_i=0$. 
We define a relative-velocity parameter by $p=\sqrt{\gamma^2-1}$, which we 
take to be small, and work in dimensional regularization with $d=4-2\epsilon$.

The polarizations of the outgoing gravitational wave are the helicity projections of the in--in one-point function of the metric perturbation at future null infinity,
\begin{align}
\kappa \varepsilon_{\pm} ^{\mu\nu} \langle h_{\mu\nu}(x) \rangle = h_+ \mp i h_\times = 
\frac{1}{4\pi r} \waveform_\pm(u, \bm n) +\cO(r^{-2}) \, ,
\end{align}
where $u=t-r$ is the retarded time and $\bm n$ is
the observation direction. 
This time-domain waveform is related to its frequency-space counterpart
$\waveformfreq_{h,\text{DR}}(\omega,\bm n)$ by
\begin{equation}
    \waveform_h(u,\bm n)=\int_0^\infty\frac{d \omega}{2\pi}\Big[e^{-i\omega u-\frac{iG\, P\cdot k}{\epsilon} (1+\Gamma)}\, \waveformfreq_{h,\text{DR}} + {\rm h.c.}|_{-h}\Big]\,,
    \label{eq:td-waveform}
\end{equation}
where the second term is the conjugate of the first after 
reversing the helicity $h$. 
Here, $k = \omega(1,\bm n)$, $P^\mu=m_1 v_1^\mu+m_2 v_2^\mu$ is the total incoming matter four-momentum, and $\Gamma=\gamma(\gamma^2-\frac32)/p^3$.
The exposed infrared (IR) divergence~\cite{Weinberg:1965nx,Porto:2012as,Caron-Huot:2023vxl} can be eliminated by shifting the retarded time. 
Because the exponent is of order $G/\epsilon$, extracting $\waveformfreq_{h,\text{DR}}$ at a given
order in $G$ requires the lower-order Fourier transforms of $\waveform_h$ to higher
orders in $\epsilon$.
The choice of asymptotic frame induces additional ambiguities in
$\waveformfreq_{h,\text{DR}}$.  We fix these by working in the canonical
frame~\cite{Veneziano:2022zwh,Georgoudis:2023eke,Bini:2024rsy,Elkhidir:2024izo,Bini:2026jwc,Elkhidir:2026ahd}, where contributions of zero-energy gravitons are discarded. 
The observable waveform, $\waveformfreq_{h}=\lim_{\epsilon\to0}\waveformfreq_{h,\text{DR}}$, determines the radiated fluxes of energy and angular momentum~\cite{Kovacs:1977uw},
\begin{equation}
\begin{aligned}
 \frac{d  E}{d \omega d \Omega}&=\frac{\omega^2}{16\pi^3\kappa^2}\sum_{h=\pm2}\,\big|\waveformfreq_{h}(\omega, \bm n)\big|^2 \ ,
  \\
 \frac{d J}{d \omega d\Omega}&=\frac{\omega}{16\pi^3\kappa^2}\sum_{h=\pm2}\,{\rm Im}\big[\waveformfreq_{h}^*\,\partial_\phi\waveformfreq_{h}(\omega, \bm n)\big] \ ,
\end{aligned}
\label{eq:fluxes}
\end{equation}
with $\phi$ the azimuthal angle about the axis defining the initial-state angular momentum~$J$.

In the PM expansion, we organize $\waveformfreq_{h}$ as
\begin{align}
\begin{split}
\waveformfreq_{h}(\omega,\bm{n})&=\sum_{k\ge 1} \waveformfreq^{(k)}_{h}(\omega, \bm{n}) \,,\\
\waveformfreq^{(k)}_{h} &\sim \cO\left((GM/b)^k\right)\,,
\end{split}
\end{align}
and $GM/b$ is assumed to be small. In the canonical BMS frame $\waveformfreq^{(1)}_{h}=0$. Lorentz invariance fixes $\waveformfreq^{(k)}_{h}$ to be a polynomial of degree $k$ in particles' masses.
Eqs.~\eqref{eq:fluxes} then give the expansion of fluxes through 
the desired order in $G$.

\section{Worldline integrand construction}

We compute the main waveform ingredient, the in--in graviton one-point function $\langle h^{\mu\nu}\rangle$, 
in the WQFT formalism~\cite{Mogull:2020sak,Jakobsen:2022psy}, whose action in linearized harmonic gauge is
\begin{equation}
    \begin{aligned}
        S = & -\frac{1}{16\pi G}\int \mathrm{d}^d x\,\sqrt{-g}\,R + \int \mathrm{d}^d x\,
        \partial^\alpha \bar{h}_{\alpha \mu} 
        \partial_\beta \bar{h}^{\mu \beta}
        \\
        & 
        -\sum_{i=1}^{2}\frac{m_i}{2}\int \mathrm{d}\tau_i\, g_{\mu\nu}(x_i)\dot{x}_i^\mu\dot{x}_i^\nu\, ;
    \end{aligned}
    \label{eq:wqft-action}
\end{equation}
$\tau_i$ and $m_i$ are the proper time and mass of body $i$.
We expand the worldlines about the straight lines, $x_i^\mu(\tau_i)=b_i^\mu+v_i^\mu\tau_i+z_i^\mu(\tau_i)$, with the initial velocities $v_i$, impact parameter $b^\mu=b_1^\mu-b_2^\mu$ orthogonal to the velocities, and the deflections $z_i^\mu$ (see e.g.~\cite{Jakobsen:2023thesis,Sauer:2026eun}).
We use the Feynman rules of Refs.~\cite{Driesse:2024feo,driesse_2025_14604438} to compute $\langle h^{\mu\nu}\rangle$. There are 41 Feynman diagrams in the $m_1 m_2^3$ sector and 75 in the $m_1^2 m_2^2$ sector. They are all trees rooted at the outgoing graviton. We generate the diagrams with the Berends--Giele recursion~\cite{Berends:1988zn} adapted to WQFT.

Because the one-point function is an in--in classical observable, 
the Schwinger--Keldysh formalism ensures that the momentum flows causally from
the leaves of the tree (sources) to the root, with all bulk and worldline propagators retarded along this flow,
$(\ell^2+i0\,\ell^0)^{-1}$ and $(\omega+i0)^{-2}$, for graviton momentum $\ell$ and worldline
frequency $\omega$.
Integrating over the proper times of worldline vertices trades every $\omega$ for scalar
products $v_i\cdot\ell$.
For a tree with $L+1$ leaves, momentum conservation at bulk vertices then yields $L$ loop-like
integrals, Fourier transforms over the momenta $q_{1,2}$ lost by the two bodies, and delta
functions imposing $q_1+q_2=k$ and $v_i\cdot q_i=0$.

The worldline formalism of Refs.~\cite{Kalin:2020mvi,Kalin:2022hph}
yields a similar construction: the integrand is obtained by substituting the solution of the worldline equations of motion 
into the in--in graviton one-point function obtained from performing
the metric path integral.
We extended the code of Ref.~\cite{Kalin:2026txf} to the graviton one-point function, 
and checked that it reproduces the WQFT integrand up to deliberately dropped scaleless integrals.

\section{Post-Newtonian Expansion}
\label{sec:pn-regions}

We evaluate the integrals in the PN expansion, organized at fixed order in $G$ as an expansion in the small-velocity parameter $p$. We choose a tetrad $\{t^\mu, e^\mu, \hat b{}^\mu = b^\mu/\sqrt{-b^2}, n^\mu\}$, where $t$ is a time-like unit vector, $\hat{b}$ and $e$ are orthonormal space-like vectors, and $n^\mu$ ($t\cdot n=0$, $n^2=-1$) points towards the observer. The tetrad is defined from the trajectories' velocities and intercepts,
\begin{align}
    v_i^\mu &= \cosh \alpha_i t^\mu + \sinh \alpha_i e^\mu
    \,, & &
        \alpha_1 - \alpha_2 = \text{arcsinh}\, p \,,
\label{eq:rapidity_difference}       
\\
    b_i^\mu &= \frac{\tanh \alpha_i}{\tanh \alpha_1-\tanh \alpha_2} b^\mu\, , & & i=1,2 \,.
\end{align}
Only the difference of the rapidities $\alpha_i$ is physical; the sum $\alpha_1+\alpha_2 = 2 \alpha_\star$ fixes the frame through a boost in the $t$--$e$ plane.

The graviton reaching the observer has momentum
\begin{equation}
k^\mu = \omega (t^\mu + n^\mu) \equiv p\, \Omega (t^\mu + n^\mu)\,,
\end{equation} 
and the PN expansion keeps 
fixed $\Omega$ and $\sqrt{-b^2}$. We split $n^\mu=n_\parallel e^\mu+n_\perp^\mu$, with $n_\parallel=-n\cdot e$, where $X_\perp^\mu$ denotes the projection of a vector $X^\mu$ orthogonal to $t^\mu$ and $e^\mu$.

We also need to decompose the momenta $q_1$ and $q_2$ in this basis. Solving $q_1+q_2=k$ and $v_i\cdot q_i=0$ gives
\begin{equation}
    \begin{aligned}
        q_1^\mu &= q_\perp^\mu+\Omega\,(\cosh \alpha_2-n_\parallel \sinh \alpha_2)e_1^\mu,\\
        q_2^\mu &= -q_\perp^\mu+p\,\Omega\, n_\perp^\mu -\Omega\,(\cosh \alpha_1-n_\parallel \sinh \alpha_1)e_2^\mu \ ,
        \\
         e_i^\mu&=\sinh \alpha_i t^\mu+\cosh \alpha_i e^\mu\, .
    \end{aligned}
    \label{eq:pn-transfer}
\end{equation}
Solving the constraints $\hdelta(v_i\cdot q_i)$ gives a Jacobian $1/p$ and leaves $q_\perp^\mu$ as the Fourier integration variable.
By Eq.~\eqref{eq:rapidity_difference}, the rapidities coincide at leading order in $p$, leading to
\begin{equation}
    \begin{split}
        q_1^\mu & = Q^\mu + \cO (p)\,, \qquad q_2^\mu = -Q^\mu + \cO (p) \, \\
        Q^\mu & = q^\mu_\perp+\Omega\,(\cosh\alpha_\star-n_\parallel\sinh\alpha_\star)\,e_\star^\mu\, .
    \end{split}
\end{equation}
Expressions simplify further in frames where $\alpha_\star=\cO(p)$, 
in which $t^\mu$ coincides with both velocities at $p=0$. The boost parameter $\alpha_\star$ interpolates between either body's rest frame, $\alpha_i = 0$, and the center-of-momentum (CoM) frame, $m_1\sinh\alpha_1+m_2\sinh\alpha_2=0$.

We parametrize the direction of the observer and the polarization of the gravitons as
\begin{align}
    t^\mu &= (1, 0, 0, 0)\,,\quad
    \hat{b}^\mu = (0, 1, 0, 0)\,,\quad
    e^\mu = (0, 0, 1, 0)\,,\nonumber\\
    n^\mu & = (0, \sin\theta \cos\phi, \sin\theta \sin\phi, \cos\theta)\,,\nonumber\\
    \varepsilon_{\pm}^\mu &= \frac{1}{\sqrt{2}} \left(\partial_\theta n^\mu(\theta,\phi) \mp i \frac{\partial_\phi  n^\mu(\theta,\phi)}{\text{sin}\,\theta}\right) \,.
\end{align}
We give the waveform as a multipole expansion in terms of spin-weighted spherical harmonics $_{\pm 2}Y_{\ell m}(\theta,\phi)$.
Quantities which do not depend on the graviton polarizations, such as the energy and the angular momentum spectra, are given in  terms of spherical harmonics $Y_{\ell m}(\theta,\phi)$.

\section{Expansion by Regions}

\begin{figure}[!t]
    \centering
    \includegraphics[width=\columnwidth]{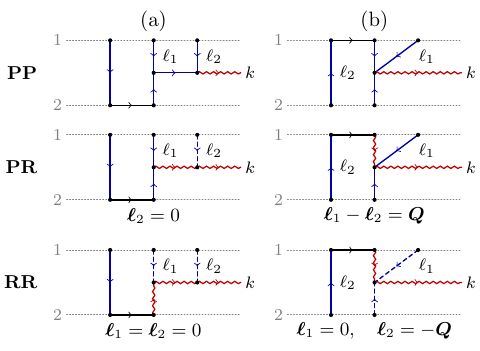}
    \caption{Selected PP, PR and RR regions for representative graphs in the two mass
    sectors; the equations under the PR and RR panels give their momenta at $\cO(p^0)$.
    Solid blue lines are potential gravitons, dashed blue lines soft-potential, and red waves radiation.}
    \label{fig:worldline-regions}
\end{figure}

Inspired by analogous computations for Higgs threshold production and 
the muon anomalous magnetic moment~\cite{Anastasiou:2015soft,Kurz:2015bia}, we perform the asymptotic expansion 
of the integrand in small velocity using the full
\textit{method of regions}~\cite{Beneke:1997zp,Jantzen:2011nz,Pak:2010pt,Jantzen:2012mw} before integral reduction. 
To our knowledge, this is the first time it has been adopted in the context of gravitational-wave physics. 
Regions are characterized by a definite scaling in the PN expansion parameter $p$ of the integrated momenta.
In each region, we expand the integrand accordingly and integrate each term over the full domain in dimensional regularization. We then sum the regions.
In units of $1/|b|$, internal graviton momenta $(r^0,|\boldsymbol r|)$ scale as $(p,1)$ (\textit{potential}), $(p,p)$ (\textit{radiation}) or $(p^2,p)$ (\textit{soft-potential}). 
The emitted graviton scales as radiation.

The choice of independent loop momenta is essential for a systematic identification of all regions. We route the loop momenta $\ell_{1,2}$ through the cut worldline propagators, so that we have $\hdelta(\ell_1\cdot v_1)\hdelta(\ell_2\cdot v_1)$ in the $m_1^3m_2$ sector and $\hdelta(\ell_1\cdot v_1)\hdelta(\ell_2\cdot v_2)$ in the $m_1^2m_2^2$ sector. The sector $m_1m_2^3$ follows by $1\leftrightarrow2$.
We decompose a loop momentum constrained by $\hdelta(\ell\cdot v_i)$ as
\begin{equation}
    \ell^\mu = \ell_\perp^\mu + \ell_\parallel\, e_i^\mu + \ell_{[v]}\, v_i^\mu\, ,
    \label{eq:cut-solution}
\end{equation}
in the basis of Sec.~\ref{sec:pn-regions}. The cut sets $\ell_{[v]}=0$, leaving $(d-2)$- and one-dimensional integrals over $\ell_\perp$ and $\ell_\parallel$, respectively.
Since $e_i\cdot t=\sinh\alpha_i=\cO(p)$, such a momentum never scales like radiation. 

\begin{figure*}[!t]
    \centering
    \includegraphics[width=\textwidth]{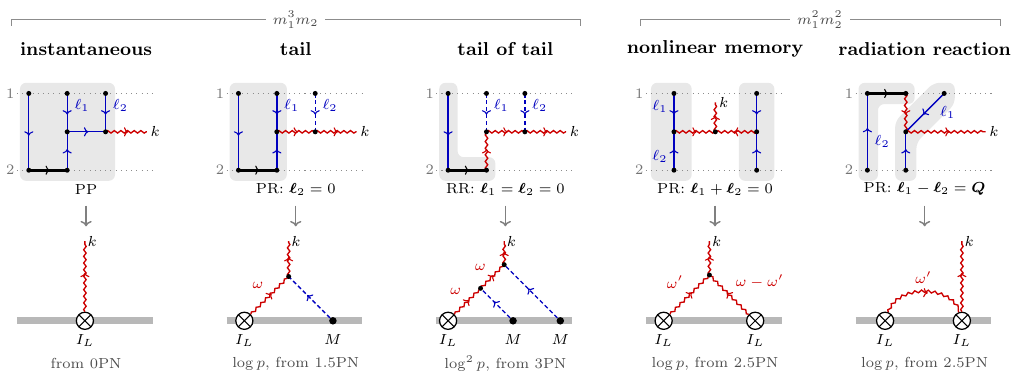}
    \caption{Regions and their interpretation in terms of PN--EFT diagrams. Top: example worldline diagrams in the different regions, following the conventions of Fig.~\ref{fig:worldline-regions}. Bottom: the multipolar picture. The shaded parts in the upper row contribute only to the near zone and shrink to a radiative multipole $I_L$ ($\otimes$) of the binary (grey bar). Isolated static lines (dashed) contribute to the mass $M$ ($\bullet$). The frequency of the emitted graviton is $\omega$, while $\omega'$ is an orbital frequency, over which we integrate.  We name the different contributions corresponding to different regions and different numbers of radiative-graviton energies. Each rescaled loop gives one power of $\log p$.  The PN order given is the lowest at which the region contributes.}
    \label{fig:region-physics}
\end{figure*}

Every internal graviton line carries a momentum $r_j^\mu=\xi_1\ell_1^\mu+\xi_2\ell_2^\mu+\xi_3q_1^\mu+\xi_4q_2^\mu$, with $\xi_i\in\{0,\pm1\}$ fixed by momentum conservation. To leading order in $p$, its spatial part is
\begin{equation}
    \boldsymbol r_j = \xi_1\boldsymbol\ell_1+\xi_2\boldsymbol\ell_2+(\xi_3-\xi_4)\boldsymbol Q+\cO(p)\,.
    \label{eq:pn-hard-cancellation}
\end{equation} 
With two loop momenta, at most two independent $\boldsymbol r_j$ can be $\cO(p)$, and momentum conservation fixes the scaling of all other lines. 
We denote with PP, PR and RR the candidate regions with none, one or two of them of $\cO(p)$. 
If momentum conservation implies $\boldsymbol{Q} = \cO(p)$, the candidate is scaleless. 
Cut conditions further prune this list. 
We discard duplicates by row reduction, in which every internal line scales as in another candidate.
For example, in Fig.~\ref{fig:worldline-regions}(b), $\boldsymbol\ell_1-\boldsymbol\ell_2 =\boldsymbol Q+\cO(p)$ with both $\boldsymbol\ell_i\sim1$ makes $q_1-\ell_1+\ell_2$ radiative (PR); further taking $\boldsymbol\ell_1\sim p$ makes $\ell_1$ and $q_2-\ell_2$ soft-potential (RR).

In all regions, we shift the loop momenta so that $\cO(p)$ lines become integration variables, choosing soft-potential ones where possible. 
We then solve the cut conditions as in Eq.~\eqref{eq:cut-solution}, rescale the $d-1$ remaining components of these momenta by $p$, 
and expand \footnote{The $i0$ of the graviton propagators matters only in these regions, where radiation gravitons can go on shell.} in $p$. 
In the PP region we expand without rescaling.
Candidate regions whose integrals are scaleless are dropped in dimensional regularization. 
Physically, soft-potential gravitons contribute only through their coupling to radiation or to the emitted graviton, which are the only sources of a scale at radiation wavelengths.
Each nonvanishing region can be mapped to near- or far-zone diagrams in the PN--EFT~\cite{Goldberger:2004jt,Goldberger:2009qd}, as shown in \cref{fig:region-physics}. 

Each rescaled loop momentum has $d-1$ free components so, with the $1/p$ Jacobian of the $q_i$ integration, the measure scales as $p^{-1+n_{\rm R}(d-1)}$ with $n_{\rm R}$ the number of rescaled loop momenta. Propagators and vertices add region-dependent powers, e.g. $p^{-2}$ per soft-potential or radiation propagator. With $d=4-2\epsilon$, the factor $p^{-2n_{\rm R}\epsilon}$ must be kept when combining the regions, since multiplied by poles it produces $\log p$ terms. 
We find three different $\epsilon$-dependent scaling factors: $p^0$, $p^{-2\epsilon}$, $p^{-4\epsilon}$ corresponding to three regions PP, PR, and RR.
The Fourier+loop integrand at this stage consists of polynomial numerators divided by powers of the leading-order propagators.

\section{Integration}

Tensor reduction~\cite{Garland:2002ak,Peraro:2020sfm} of the contractions between the polarization tensor and loop momenta, with the external
kinematics in four dimensions and the loop momenta in $d$ dimensions, yields scalar integrals multiplying two tensor structures, $(\varepsilon\cdot\hat b)^2$ and $(\varepsilon\cdot\hat b)(\varepsilon\cdot e)$.
The third, $(\varepsilon\cdot e)^2$, is not independent because $\varepsilon^{\mu\nu}\eta_{\mu\nu}=0$ and $\varepsilon\cdot t=\varepsilon\cdot k = 0$.

As in Refs.~\cite{Brunello:2024ibk,Brunello:2025eso}, we treat the Fourier transform to impact parameter space on the same footing as the loop integrals,
and treat the delta functions as cut propagators~\cite{Anastasiou:2002yz}. In two
of the three regions (PP and RR), all integrals arise from a single family.
In the third region (PR), there are three integral families.  In the RR region,
it turns out that the Fourier integral factorizes.  In the PR region,
two kinds of integrals arise: factorizing and `nested' (where an inner loop
can be integrated exactly in $\epsilon$).  The former has one family,
the latter two.
Integration-by-parts reduction~\cite{Chetyrkin:1981qh,Tkachov:1981wb,Laporta:2000dsw} generates 18, 4, 6, and 12 master integrals in the PP, factorizing PR, RR families, 
and across all nested PR families, respectively.

We compute all masters by direct integration and differential equations (see App.~\ref{app:topologies}). 
With $z=\Omega|b|$, the results involve elementary functions of $z$, 
the Bessel functions $K_\nu(z)$; their second $\nu$-derivatives at $\nu=0,1$;
the exponential integral ${\rm Ei}(-2z)$; and the integrals~\cite{Bini:2024ijq}
\begin{equation}
    \int_1^\infty\!\frac{d  \sigma\,e^{-z\sigma}}{\sqrt{\sigma^2-1}}\,\Big\{\log(1+\sigma),\,{\rm arccosh}\,\sigma,\,\frac{{\rm arccosh}\,\sigma}{\sqrt{\sigma^2-1}}\Big\}\,,
\label{eq:pv-integrals}
\end{equation}
together with their $z$-derivative.  The exponential integral ${\rm Ei}(-2z)$ appears among the master integrals but drops out of the final expression for the waveform.

\section{Results and checks: PN expansion of the waveform and fluxes}\label{sec:results}

We obtained the NNLO waveform through relative \PNreachText\ order (i.e. $\cO(\PNreach)$), and the corresponding energy and angular momentum fluxes and spectra. 
We have placed our analytical results in the accompanying \href{https://doi.org/10.5281/zenodo.25063521}{Zenodo} repository~\cite{Brunello:2026zenodo}.
Here, we discuss some of their features.

The gravitational wave memory, $\Delta\waveform_h=\waveform_h(u\to+\infty)-\waveform_h(u\to-\infty)$, is given by the $1/\omega$ pole of the waveform.
Its linear part is entirely given by soft-graviton factors in terms of exact incoming and outgoing momenta~\cite{Saha:2019tub,Sahoo:2021ctw}. Our results reproduce this structure.
Its non-linear part~\cite{Christodoulou:1991cr,Thorne:1992sdb} first appears at $\cO(G^4)$, from diagrams in which the observed graviton attaches through a cubic vertex to two tree-level radiation gravitons, and depends on the lower-order energy flux.
We matched the results of Refs.~\cite{Georgoudis:2025vkk,Bini:2026vaq}.

We compared our results with the MPM frequency-space waveform of Refs.~\cite{Bini:2024ijq,Bini:2026dvn,Bini:2026jwc}. To match these results, we need to align to its coordinate and BMS frames. 
First, we rotate by half the scattering angle $\chi$ through $\Ord(G^2)$,  
$\phi\to\phi+\chi/2$, to a frame in which the particles' trajectories are symmetric in time. 
Then, we map to the intrinsic BMS frame with the supertranslation~\cite{Veneziano:2022zwh} 
\begin{equation}
    \waveformfreq_h\to\exp\!\Big[2iG\sum_{i=1}^{2}m_i\,{\Big[}(k\cdot v_i)\log\frac{k\cdot v_i}{\omega}{\Big]_{\ell\neq1}}\Big]\,\waveformfreq_h\,,
    \label{eq:intrinsic}
\end{equation}
with the $\ell=1$ harmonic removed~\cite{Bini:2026dvn,Bini:2026jwc}, which restores the Coulombic shear of the incoming bodies~\cite{Elkhidir:2026ahd}.
Finally, we shift the retarded time $u\to u+\Delta T$, with $\Delta T$ 
equal to half the time delay~\cite{Caron-Huot:2023vxl} through $\cO(G^2)$, after resumming the IR divergences in the exponential, and keeping track of the $\epsilon/\epsilon$ terms~\cite{Bini:2024rsy,Georgoudis:2024pdz}. 
We find perfect agreement with the quadrupole and octupole through 3.5PN~\cite{Bini:2026dvn,Bini:2026jwc}.

\begin{figure}[!t]
    \centering
    \includegraphics{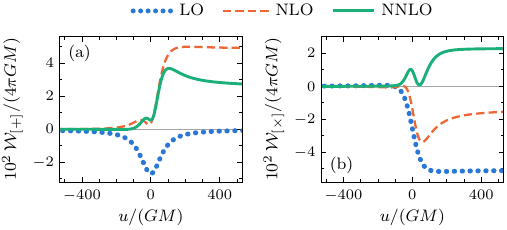}
    \caption{The 5.5PN LO, NLO and NNLO terms of the $[+]$ (left) and $[\times]$ (right) polarizations, rescaled by powers of $\pi GM/(|b|p^2)$, for equal masses, with $p=0.436$,
    $|b|=75\,GM/2$ and $(\theta,\phi)=(\pi/4,\pi/2)$.
    }
    \label{fig:pieces}
\end{figure}

\begin{figure}[!t]
    \centering
    \includegraphics{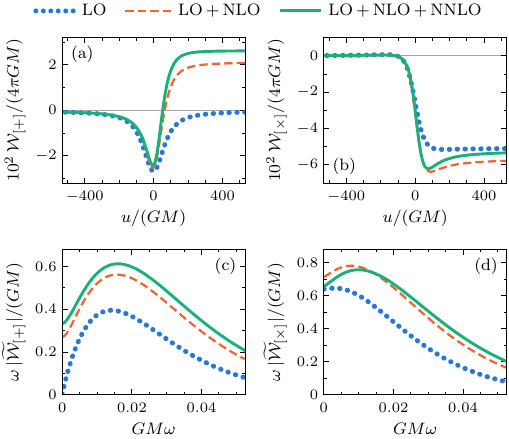}
    \caption{Assembled 5.5PN waveform for the kinematics of Fig.~\ref{fig:pieces}: time (a), (b) and frequency (c), (d) domain, $[+]$ (left) and $[\times]$ (right) polarizations.}
    \label{fig:waveform}
\end{figure}

\begin{figure}[!t]
    \centering
    \includegraphics{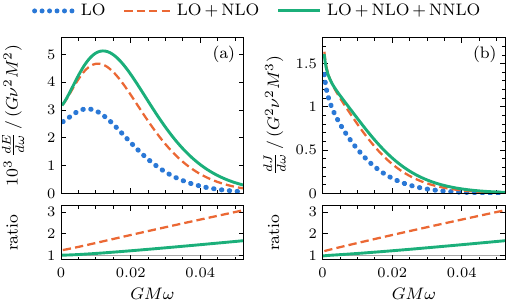}
    \caption{Energy (a) and angular-momentum (b) spectra for the kinematics of Fig.~\ref{fig:pieces}; lower panels: ratios of consecutive curves, (LO\,+\,NLO)/LO and (LO\,+\,NLO\,+\,NNLO)/(LO\,+\,NLO).}
    \label{fig:spectra}
\end{figure}

We compare the shapes of the LO $(\waveform^{(2)}_h)$, NLO  $(\waveform^{(3)}_h)$ and NNLO   $(\waveform^{(4)}_h)$ components of the time-domain waveform in Fig.~\ref{fig:pieces}. 
Depending on the polarization, they may exhibit a different number of local maxima, as well as different memory contributions. 
In the PN and weak-field regime, however, the higher-order contributions are suppressed by factors of $\pi GM/(|b|p^2)$, which is small. In Fig.~\ref{fig:waveform} we plot the assembled 5.5PN waveform through LO, NLO and NNLO, both in time and in frequency domains.
We picked an artificially-large $\pi GM/(|b|p^2)$ in order to show the shape differences between orders. As for individual components, the higher-order effects depend on the polarization. In the direction chosen, the $[+]$ polarization exhibits a substantially faster falloff before settling to a nonvanishing memory, unlike at LO.

The frequency domain waveform through $\cO(G^4)$ determines the energy and angular momentum fluxes and spectra through $\cO(G^5)$. We plot the latter in Fig.~\ref{fig:spectra}. 
We recover the Newtonian energy spectrum (lowest PN order) of Ref.~\cite{DeVittori:2012da}, and that of Ref.~\cite{Bini:2026vaq} at $\cO(G^3)$ and $\cO(G^4)$. 
The total radiated energy, obtained by integrating the spectrum over $\omega$, agrees with Refs.~\cite{Herrmann:2021lqe,Dlapa:2022lmu} at order $\cO(G^3)$ and $\cO(G^4)$, and with Refs.~\cite{Bini:2021gat,Bini:2022enm} through relative 3PN up to $\cO(G^5)$ and with Ref.~\cite{Driesse:2024feo} at leading order in the symmetric mass ratio. 
At $\cO(G^5)$, through order $p^5$, it reads
\begin{widetext}
\begin{equation}
\begin{split}
E_\text{rad}\big|_{G^5}&= \frac{G^5M^6\nu^2}{|b|^5}\bigg\{
\frac{122\pi}{5\,p^3} +\Big[\frac{13831}{280} -\frac{323}{10}\nu\Big]\frac{\pi}{p} +\frac{297\pi^3}{20} +\Big[{-}\frac{64579}{5040} -\frac{2857}{840}\nu +\frac{96}{5}\nu^2\Big]\pi p\\
&\quad +\Big[\frac{9216}{35} -\frac{24993\pi^2}{1120} +\Big(\frac{296}{25}-\frac{612\pi^2}{35}\Big)\nu\Big]\pi p^2\\
&\quad +\Big[\frac{29573617463}{310464000} -\frac{10593}{350}\log\frac{p}{2} +\frac{99\pi^2}{10} +\Big(\frac{2115209}{20160}-\frac{4059\pi^2}{640}\Big)\nu +\frac{15541}{6720}\nu^2 -\frac{1213}{80}\nu^3\Big]\pi p^3\\
&\quad +\Big[{-}\frac{384}{7} +\frac{1577\pi^2}{1120} +\Big(\frac{110379\pi^2}{4480}-\frac{87281}{525}\Big)\nu +\Big(\frac{11871\pi^2}{1120}-\frac{148}{25}\Big)\nu^2\Big]\pi p^4\\
&\quad +\Big[{-}\frac{1637965903901}{18834816000} +\frac{398799}{19600}\log\frac{p}{2} -\frac{3\pi^2}{112} +\Big(\frac{15669675247}{60368000}+\frac{860511}{2450}\log\frac{p}{2}-\frac{3780111\pi^2}{573440}\Big)\nu\\
&\quad \quad +\Big(\frac{4059\pi^2}{1280}-\frac{733861}{13440}\Big)\nu^2 +\frac{143}{160}\nu^3 +\frac{829}{64}\nu^4\Big]\pi p^5+\cO(p^6)\bigg\}\,.
\label{eq:Erad}
\end{split}
\end{equation}
\end{widetext}
The full expression through relative \PNreachText{} is in the ancillary file~\cite{Brunello:2026zenodo}.
Unlike the energy, $J_\text{rad}$ depends on the BMS frame. 
Transforming to the intrinsic frame as in Eq.~\eqref{eq:intrinsic}, our total $J_\text{rad}$ reproduces Ref.~\cite{Damour:2020tta} at $\cO(G^2)$, Ref.~\cite{Manohar:2022dea} at $\cO(G^3)$, Refs.~\cite{Bohnenblust:2610.26822,Georgoudis:2610.24072} at $\cO(G^4)$, and Refs.~\cite{Bini:2021gat,Bini:2022enm} through relative 3PN up to $\cO(G^5)$. 
At $\cO(G^5)$ it also agrees with Ref.~\cite{Geralico:2026efi} at leading order in $\nu$; our results are new starting at a relative 3.5PN order. 

\section{Conclusions}

In this Letter, we computed the gravitational waveform arising
from the scattering of two compact bodies to $\cO(G^4)$,
expanding in velocity through relative order {\PNreachText}.  We
combined the worldline formalism with the method of regions at 
the integrand level.
We then obtained expressions for the energy, linear and angular momentum along
with their respective fluxes and spectra.  We recovered known results and extended them up to $\cO(G^5)$ and \PNreachText.

The computational strategy can be extended to higher orders, but the complexity and time grow exponentially with the order in velocity. 
Fluxes and spectra to the higher order
would follow easily. It would be interesting to attempt a resummation of the resulting series.
The integrals are also interesting in their own right. In the PN expansion they evaluate to Bessel functions, exponential integrals and Laplace transforms of elementary functions. Their exact velocity dependence may involve non-trivial geometries, as in other high-order relativistic calculations~\cite{Ruf:2021egk, Brammer:2025rqo, Klemm:2024wtd}. Interestingly, elliptic functions appear already in the small velocity expansion before Fourier transform to impact-parameter space.
Connecting scattering and bound-state waveforms is still a work in
progress. 
Ref.~\cite{Adamo:2024oxy} showed how to continue the LO waveform in rapidity to the bound regime. At fixed order in $G$, however, the resulting expression does not recover periodic bound motion. 
Ref.~\cite{Kalin:2026mtb} has extended the B2B map to frequency-domain waveforms sourced by local-in-time multipoles, incorporating only the tail effects that enter as frequency-dependent multiplicative factors.
Ref.~\cite{DeAngelis:2026ymn} has proposed an extension of the PN--EFT and the worldline EFT to split the computation of the equations of motion (valid for any initial boundary conditions) from the waveform computation for a generic trajectory.
Ref.~\cite{Khalaf:2026jaz} proposed a different strategy for QED
using an expansion around an exact, non-radiating bound solution of the time-symmetric (Wheeler--Feynman) two-body problem (see also
Refs.~\cite{Kim:2024svw,Kim:2025gis,Brandhuber:2025igz,Gonzo:2026yha} for a related formalism).
The Feynman rules coincide for scattering and bound motion up to substituting
in the background trajectory. 
An analogous strategy for linearized gravity would make use of the time-symmetric circular solution of Ref.~\cite{Friedman:2005rx}.
The integrands of bound-state waveforms are
closely related to those for unbound motion, like in the MPM formalism and the PN-EFT.
In all these approaches, hereditary effects can be computed directly in the bound regime, and thus need not be continued from the scattering domain. 

\begin{acknowledgments}
S.D.A. thanks Vincent F.~He and Julio Parra-Martinez for collaboration on related topics.
R.R. thanks Zvi Bern, Michael Ruf, Matteo Sergola, Sid Smith, Matthias Wilhelm and Mao Zeng for collaboration on related topics.
G.B.'s research was supported by the Italian MIUR under contract 20223ANFHR (PRIN2022), by the ERC (NOTIMEFORCOSMO, 101126304), and by the INFN initiatives \textit{Amplitudes} and \textit{TPPC}.
S.D.A.'s research was supported by the Agence Nationale de la Recherche (ANR) under the grant agreement \href{https://doi.org/10.67599/ANR-26-CE31-0025}{QFTtoGWs}.  
D.A.K.'s research was supported by the European Research Council (ERC) under the European Union's research and innovation program grant agreement ERC-AdG-885414 ('Ampl2Einstein'). 
R.R.~was supported by the U.S.  Department of Energy (DOE) under award number~DE-SC00019066; part of this work was done while R.R. was also supported by a Senior Fellowship at the Institute for Theoretical Studies, ETH Z\"urich.
F.T. is supported by the National Natural Science Foundation of China
(NSFC) under grant No.~1267050088.
For the purpose of open access, the authors grant a Creative Commons Attribution (CC BY) license to any Author Accepted Manuscript version arising from this submission.
This project has received funding from the European Research Council (ERC) under the European Union’s Horizon Europe research and innovation program,
under Grants listed above. Views and opinions expressed are however those of the authors alone and do not necessarily reflect those of the European Union. The European Union cannot be held responsible for them.
We used {\tt Mathematica}~\cite{Wolfram:2025mathematica} and {\tt FORM/TFORM}~\cite{Ruijl:2017form,Tentyukov:2007tform} for symbolic manipulations, and the package \texttt{utils}~\cite{Chestnov:2025utils} for auxiliary routines and \texttt{DdimPackage}~\cite{DeAngelis:DdimPackage} for vector algebra in {\tt Mathematica}.
We used {\tt LiteRed2}~\cite{Lee:2013litered,Lee:2026litered2}, {\tt CALICO}~\cite{Bertolini:2025calico} and {\tt FIRE7}~\cite{Smirnov:2025fire7} for integration-by-parts identities, {\tt Fermat}~\cite{Lewis:fermat} through {\tt Fermatica}~\cite{Lee:2025fermatica} for rational-function algebra, and {\tt FiniteFlow}~\cite{Peraro:2019finiteflow} for IBP reduction and rational reconstruction.

\textbf{Use of AI.}
The computational strategy was outlined by the authors; 
AI tools have been used substantially for the implementations and optimizations.
We take full responsibility for the results shared in this paper.

\end{acknowledgments}

\bibliographystyle{utphys.bst}
\bibliography{draft}
\clearpage
\onecolumngrid
\appendix
{\emergencystretch=2em
\section*{Supplemental Material}

\section{WQFT diagrams for the NNLO graviton one-point function}

\begin{figure*}[h!]
    \centering
    \includegraphics[width=\textwidth]{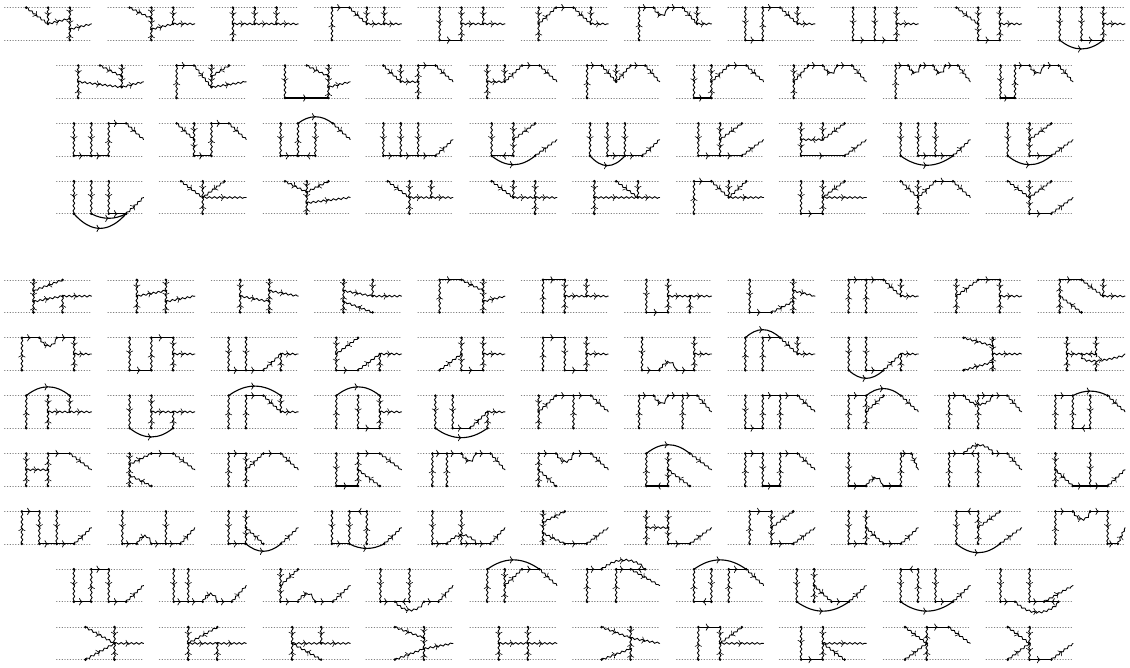}
    \caption{Worldline diagrams with at least one non-scaleless PN region.
    The first four rows show the $m_1^3m_2$ sector and the last seven show
    the $m_1^2m_2^2$ sector. Exchanging the bodies in the first sector
    gives the $m_1m_2^3$ diagrams. In each panel, the upper worldline
    represents body 1 and the lower worldline represents body 2.
    The arrows indicate the causal flow in the propagators.}
    \label{fig:worldline-graphs}
\end{figure*}

The worldline diagrams required for the NNLO calculation are shown in
Fig.~\ref{fig:worldline-graphs}.

\section{Comparison with KMOC}
In following the KMOC approach~\cite{Kosower:2018adc, Cristofoli:2021vyo}, we initially build purely virtual and cut term integrands.  
We construct only the parts that have non-vanishing contributions in the classical limit. To this end, a spanning set of generalized cuts contains 22 elements, and yields 182 top-level (cubic) contributions. 

In the virtual contribution, subtleties arise in the classical limit from matter propagators separated solely
by the emission of a graviton taken on shell.  In this case, the two
matter propagators become linearly dependent in the classical
limit, which creates a problem
for IBP reduction.  The conceptually simplest solution is to partial-fraction
the integrand before reduction.  One strategy to build
the virtual contribution's integrand is to merge its spanning cuts~\cite{UnitarityMethod,Fusing}.
That merging should be done \textit{before\/} taking the classical
limit, in order to avoid ambiguities.  At NNLO, this issue can
also arise in the cut contribution, as it too contains loop amplitudes.

The cut contribution also hides another subtlety: spanning cuts don't
distinguish separate contributions where a bubble has `slid' along
a propagator.  The solution here is to combine contributions before
taking the classical limit.  This eliminates pinch singularities
regulated by the $i\varepsilon$ prescription.

Another subtlety relates to bubbles on external lines. Such contributions to the virtual term vanish in dimensional regularization.  They almost
vanish in the cut term, but leave behind a contribution from zero-energy gravitons. These contributions are related to BMS transformations~\cite{Elkhidir:2026ahd},
best viewed as large gauge transformations.  Should we choose the 
canonical frame as in our worldline calculation, we can ignore them.

We can relate the KMOC and worldline approaches
to classical scattering observables~\cite{Ajith:2024fna,Capatti:2024bid,%
Bautista:2026ozj}. 
Worldline methods treat the bodies as point particles from the outset and compute observables as tree-level one-point functions of suitable operators, 
as perturbative solutions of the classical equations of motion around a straight line. Consequently propagators have a definite arrow of time.
In contrast, KMOC builds final-state (in--in) expectation values out of in--out space-time amplitudes in the quantum theory, and subsequently extracts their classical limit. As such, the retardation of propagators is emergent. 
We can use a Schwinger proper-time parametrization to connect the two
approaches. 
Each Schwinger parameter can be viewed as the proper-time interval between two successive interactions with mediators. 
Together with the Fourier variable of the final on-shell delta function, these intervals then assign a proper time to every vertex. 
The sum over orderings of messenger vertices ultimately yields a single unrestricted integral over vertices' Schwinger proper times.
The classical limit can be viewed as a soft expansion.  It in turn becomes an expansion in proper-time contractions, 
and the linearized matter propagators of the amplitude become worldline propagators~\cite{Ajith:2024fna,Capatti:2024bid,Bautista:2026ozj}.

As the interaction vertices are local and the same in the two formalisms, to 
establish the connection precisely one needs to clarify the boundary conditions defining the proper-time Green's function. 
As in all cases that have been explicitly worked out~\cite{Capatti:2024bid,Caron-Huot:2023vxl,Biswas:2024ept}, the retarded worldline propagators of the in--in worldline formalisms are expected to appear only after KMOC's virtual and cut contributions are combined and the cancellation of classically singular terms is expected to become manifest at the integrand level.
It remains an interesting problem to establish a general integrand-level proof of this relation.

\section{Integral topologies}\label{app:topologies}
For every region, the integrals can be organized in integral topologies in $D=d-1$ dimensions, and we denote
\begin{equation}
\int_{q,\ell_1,\dots,\ell_L}\equiv\int\frac{d^Dq\,d^D\ell_1\cdots d^D\ell_L}{(2\pi)^{(L+1)D}}\,.
\end{equation}
All vectors are spatial, $\ell^2=-|\bm\ell|^2$.
At two loops we find five different topologies belonging to the different regions (PP, PR, RR), four of which are shown in Fig.~\ref{fig:topo-2L}.
\begin{figure}[!t]
\centering
\includegraphics[scale=0.8]{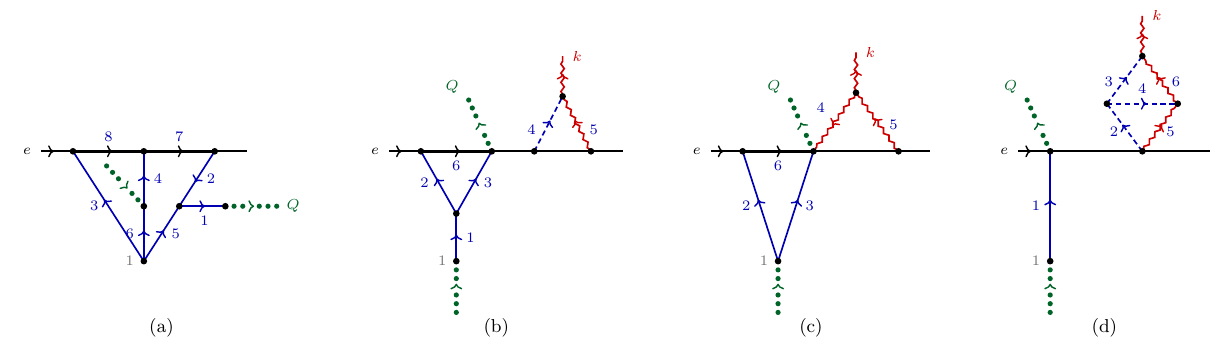}
\caption{Two-loop topologies: (a) PP, Eq.~\eqref{eq:topo-PP}; (b) factorized PR, Eq.~\eqref{eq:topo-PR}; (c) nested PR, $\mathcal M_1$ of Eq.~\eqref{eq:topo-M}; (d) RR, Eq.~\eqref{eq:topo-RR}. Line $i$ is the denominator $\mathcal D_i$ and arrows 
indicate the momentum flow. The thick line denotes $e$ and corresponds to the worldline propagators; $Q$ is in dotted green and the emitted graviton $k$ in red. Graviton lines follow the conventions of Fig.~\ref{fig:worldline-regions}.}
\label{fig:topo-2L}
\end{figure}
\paragraph{PP region}
The integrals belonging to the PP region, shown in Fig.~\ref{fig:topo-2L}(a), can be recast in terms of a single integral topology,
\begin{equation}
I^{\rm PP}_{a_1,\dots,a_{14}}=\int_{q,\ell_1,\ell_2}e^{iq\cdot b}\,\hdelta(q\cdot e)\,\frac{\mathcal D_{9}^{-a_{9}}\mathcal D_{10}^{-a_{10}}\mathcal D_{11}^{-a_{11}}\mathcal D_{12}^{-a_{12}}\mathcal D_{13}^{-a_{13}}\mathcal D_{14}^{-a_{14}}}{\mathcal D_{1}^{a_{1}}\mathcal D_{2}^{a_{2}}\mathcal D_{3}^{a_{3}}\mathcal D_{4}^{a_{4}}\mathcal D_{5}^{a_{5}}\mathcal D_{6}^{a_{6}}\mathcal D_{7}^{a_{7}}\mathcal D_{8}^{a_{8}}}\,,
\label{eq:topo-PP}
\end{equation}
where
\vspace{-3pt}\begin{align*}
\mathcal D_{1}&=Q^2,&\mathcal D_{2}&=\ell_1^2,&\mathcal D_{3}&=\ell_2^2,&\mathcal D_{4}&=(\ell_1-\ell_2)^2,\\
\mathcal D_{5}&=(\ell_1-Q)^2,&\mathcal D_{6}&=(\ell_1-\ell_2-Q)^2,&\mathcal D_{7}&=e\cdot \ell_1-i0,&\mathcal D_{8}&=e\cdot \ell_2-i0;\\[3pt]
\mathcal D_{9}&=q\cdot n,&\mathcal D_{10}&=\ell_1\cdot n,&\mathcal D_{11}&=i\,\ell_1\cdot b,&\mathcal D_{12}&=\ell_2\cdot n,\\
\mathcal D_{13}&=i\,\ell_2\cdot b,&\mathcal D_{14}&=i\,q\cdot b.
\end{align*}
The top topologies appearing in the computation are $\{1,2,3,4,5\}$, $\{1,2,3,4,6\}$, $\{1,2,4,5,6\}$, $\{1,3,4,5,6\}$, $\{2,3,4,5,6\}$, $\{2,3,4,5,7\}$, $\{2,3,5,6,7\}$, $\{2,3,6,7,8\}$ and $\{3,4,5,7,8\}$, where $\{1,2,3,4,5\}$, $\{1,2,3,4,6\}$ and $\{1,3,4,5,6\}$ are related by loop-momentum shifts.
After IBP reduction, we find 18 master integrals lying in the nine sectors shown in Fig.~\ref{fig:PP-masters}, two per sector.
\begin{figure}[t!]
\centering
\includegraphics[width=0.8\textwidth]{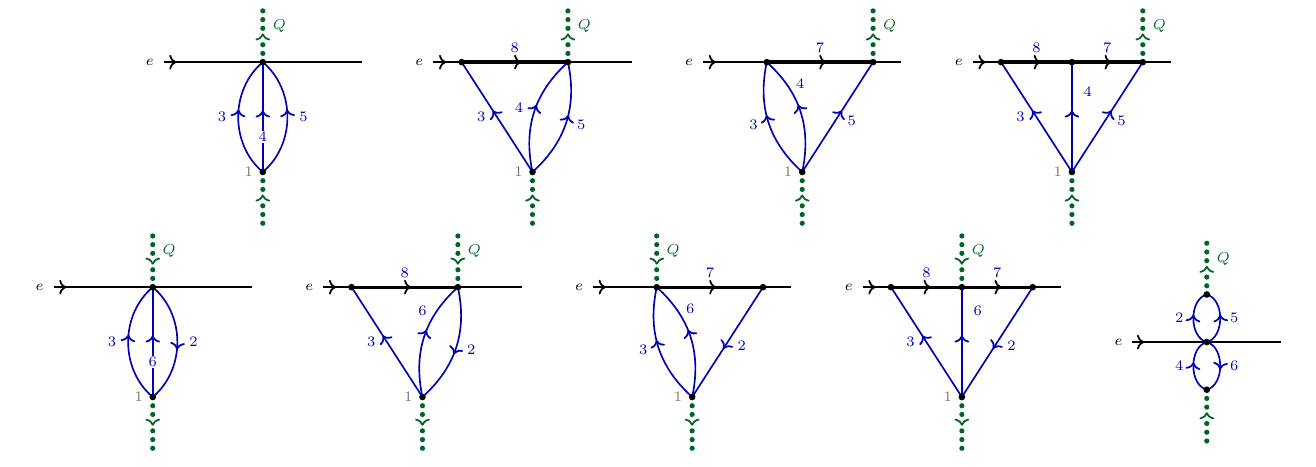}
\caption{Sectors of the PP master integrals, following the conventions of Figures~\ref{fig:worldline-regions},~\ref{fig:topo-2L}.}
\label{fig:PP-masters}
\end{figure}
We evaluated the integrals using a loop-by-loop approach, where we first perform the two-loop integration and then the Fourier transform, with the methods introduced in Ref.~\cite{Brunello:2024ibk}.
The two-loop integrals depend on $q$ only through $x=q^2/\Omega^2$.
We evaluated them via canonical differential equations. 
We find 33 loop-only master integrals, 15 of which enter the waveform.
The canonical form is elliptic. It is expressed in terms of the complete elliptic period $\psi=\tfrac{2}{\pi}K(x)$. 
The canonical matrix depends on $\psi$, $\psi'$, and on the letters ${x,\ 1-x, \ \frac{1-\sqrt{1-x}}{1+\sqrt{1-x}},\  \frac{1-\sqrt{x}}{1+\sqrt{x}}}$.
The period enters through the elliptic kernels
\begin{equation}
\frac{dx}{\psi^2\,x(1-x)},\qquad \frac{\psi^2\,(1+14x+x^2)\,dx}{x(1-x)},\qquad \frac{\psi\,dx}{1-x}\, .
\end{equation}
The structure of the canonical matrix is shown in Fig.~\ref{fig:PP-de}.
\begin{figure}[!t]
\centering
\includegraphics{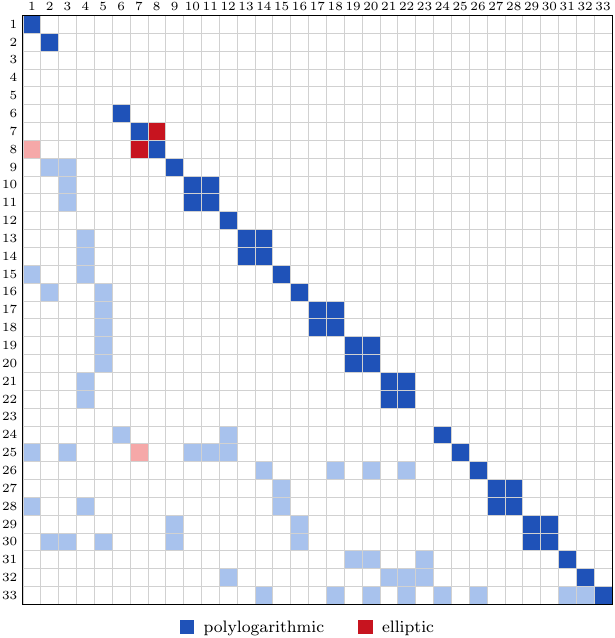}
\caption{Nonzero entries of the canonical matrix $B$ of the 33 loop-only PP masters, $\partial_x J=\epsilon\,B\,J$. Blue entries are polylogarithmic and red entries contain the period $\psi$; dark entries lie in the diagonal blocks, light ones off them.}
\label{fig:PP-de}
\end{figure}
After Fourier transforming, the elliptic functions disappear and the masters are expressed through the functions introduced in Eq.~\eqref{eq:pv-integrals}.
For example, the period $\psi=\tfrac2\pi K(x)$ has the integral representation
\begin{equation}
\psi=\frac{2\Omega}{\pi}\int_0^1\frac{dt}{1-t^2}\,\frac{1}{\sqrt{-q^2+\frac{\Omega^2}{1-t^2}}}\,.
\end{equation}
Reversing the order of integration gives a one-fold integral of an exponential that gives a Bessel function,
\begin{equation}
\int_q e^{iq\cdot b}\,\hdelta(q\cdot e)\,\psi=\frac{\Omega}{\pi^2|b|}\int_0^1\frac{dt}{1-t^2}\,e^{-z/\sqrt{1-t^2}}=\frac{\Omega}{\pi^2|b|}\int_1^\infty\frac{d\sigma\,e^{-z\sigma}}{\sqrt{\sigma^2-1}}=\frac{\Omega\,K_0(z)}{\pi^2|b|}\,.
\end{equation}

\paragraph{Factorized PR region}
In the factorized PR region the integral topology, shown in Fig.~\ref{fig:topo-2L}(b), reads
\begin{equation}
I^{\rm PR}_{a_1,\dots,a_{14}}=\int_{q,\ell_1,\ell_2}e^{iq\cdot b}\,\hdelta(q\cdot e)\,\frac{\mathcal D_{7}^{-a_{7}}\mathcal D_{8}^{-a_{8}}\mathcal D_{9}^{-a_{9}}\mathcal D_{10}^{-a_{10}}\mathcal D_{11}^{-a_{11}}\mathcal D_{12}^{-a_{12}}\mathcal D_{13}^{-a_{13}}\mathcal D_{14}^{-a_{14}}}{\mathcal D_{1}^{a_{1}}\mathcal D_{2}^{a_{2}}\mathcal D_{3}^{a_{3}}\mathcal D_{4}^{a_{4}}\mathcal D_{5}^{a_{5}}\mathcal D_{6}^{a_{6}}}\,,
\label{eq:topo-PR}
\end{equation}
where
\vspace{-3pt}\begin{align*}
\mathcal D_{1}&=Q^2,&\mathcal D_{2}&=\ell_1^2,&\mathcal D_{3}&=(\ell_1-Q)^2,&\mathcal D_{4}&=\ell_2^2,\\
\mathcal D_{5}&=\ell_2^2-2\Omega\,\ell_2\cdot n,&\mathcal D_{6}&=e\cdot \ell_1-i0;\\[3pt]
\mathcal D_{7}&=\ell_1\cdot \ell_2,&\mathcal D_{8}&=\ell_2\cdot q,&\mathcal D_{9}&=q\cdot n,&\mathcal D_{10}&=\ell_1\cdot n,\\
\mathcal D_{11}&=i\,\ell_1\cdot b,&\mathcal D_{12}&=e\cdot \ell_2,&\mathcal D_{13}&=i\,\ell_2\cdot b,&\mathcal D_{14}&=i\,q\cdot b.
\end{align*}
The top topologies, in both mass sectors, are $\{1,2,3,4,5\}$ and $\{2,3,4,5,6\}$.
After IBP reduction, we find four master integrals lying in the two sectors shown in Fig.~\ref{fig:PR-masters}, two per sector. 
The integrals factorize into a product of a one-loop tadpole and a one-loop integral in the P region and we evaluate them by direct integration.

\begin{figure}[t!]
\centering
\includegraphics[scale=0.8]{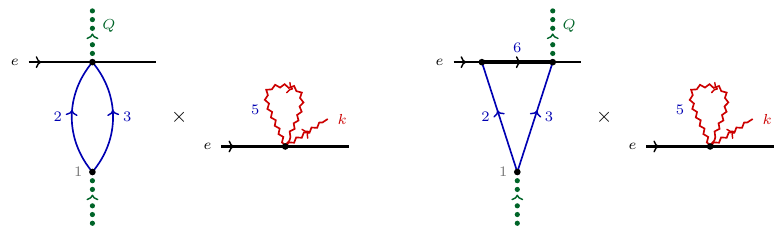}
\caption{Sectors of the PR master integrals, following the conventions of Figures~\ref{fig:worldline-regions},~\ref{fig:topo-2L}.}
\label{fig:PR-masters}
\end{figure}

\paragraph{Nested PR region}
In the nested PR region of $m_1^2m_2^2$ we find the integral topologies $\mathcal M_{1}$ and $\mathcal M_{2}$, the first of which, shown in Fig.~\ref{fig:topo-2L}(c), reads
\begin{equation}
I^{\mathcal M_1}_{a_1,\dots,a_{14}}=\int_{q,\ell_1,L_2}e^{iq\cdot b}\,\hdelta(q\cdot e)\,\frac{\mathcal D_{7}^{-a_{7}}\mathcal D_{8}^{-a_{8}}\mathcal D_{9}^{-a_{9}}\mathcal D_{10}^{-a_{10}}\mathcal D_{11}^{-a_{11}}\mathcal D_{12}^{-a_{12}}\mathcal D_{13}^{-a_{13}}\mathcal D_{14}^{-a_{14}}}{\mathcal D_{1}^{a_{1}}\mathcal D_{2}^{a_{2}}\mathcal D_{3}^{a_{3}}\mathcal D_{4}^{a_{4}}\mathcal D_{5}^{a_{5}}\mathcal D_{6}^{a_{6}}}\,,
\label{eq:topo-M}
\end{equation}
where
\vspace{-3pt}\begin{align*}
\mathcal D_{1}&=Q^2,&\mathcal D_{2}&=\ell_1^2,&\mathcal D_{3}&=(\ell_1-Q)^2,&\mathcal D_{4}&=L_2^2+(e\cdot\ell_1+i0)^2,\\
\mathcal D_{5}&=(L_2+\Omega n)^2+(e\cdot\ell_1+\Omega+i0)^2,&\mathcal D_{6}&=e\cdot \ell_1-i0;\\[3pt]
\mathcal D_{7}&=\ell_1\cdot L_2,&\mathcal D_{8}&=L_2\cdot q,&\mathcal D_{9}&=q\cdot n,&\mathcal D_{10}&=\ell_1\cdot n,\\
\mathcal D_{11}&=i\,\ell_1\cdot b,&\mathcal D_{12}&=e\cdot L_2,&\mathcal D_{13}&=i\,L_2\cdot b,&\mathcal D_{14}&=i\,q\cdot b.
\end{align*}
Here $L_2$ is the spatial momentum of the soft lines, whose energy is fixed by the cut to $e\cdot\ell_1$.
$\mathcal M_2$ is $\mathcal M_1$ with $\mathcal D_6$ replaced by $\mathcal D_6'=\Omega+e\cdot\ell_1-i0$.
The top topology of both families is $\{2,3,4,5,6\}$.
After IBP reduction, we find 12 master integrals, lying in the sectors shown in Fig.~\ref{fig:M-masters}: eight without a worldline propagator, common to $\mathcal M_1$ and $\mathcal M_2$, two with $\mathcal D_5\mathcal D_6$ in $\mathcal M_1$, and two with $\mathcal D_4\mathcal D_6'$ in $\mathcal M_2$.

The masters do not factorize: the radiation loop depends on $\ell_1$ through its energy, $e\cdot\ell_1$ or $e\cdot\ell_1+\Omega$. 
We evaluate them by direct integration. Integrating out the radiation loop at fixed $e\cdot\ell_1$ we obtain a non-integer power of $e\cdot\ell_1+i0$ or $e\cdot\ell_1+\Omega+i0$, and the remaining one-loop integral is evaluated in position space along the worldline.

\begin{figure}[t!]
\centering
\includegraphics[scale=0.8]{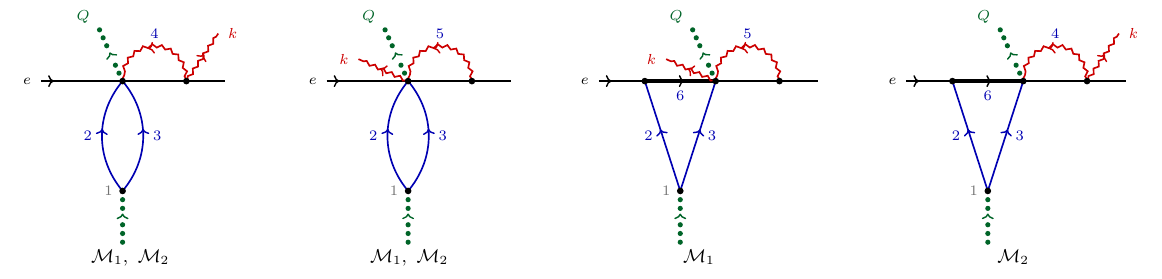}
\caption{Sectors of the master integrals of the nested PR region, following the conventions of Figures~\ref{fig:worldline-regions},~\ref{fig:topo-2L}.}
\label{fig:M-masters}
\end{figure}

\paragraph{RR region}
In the RR region the integral family, shown in Fig.~\ref{fig:topo-2L}(d), reads
\begin{equation}
I^{\rm RR}_{a_1,\dots,a_{14}}=\int_{q,\ell_1,\ell_2}e^{iq\cdot b}\,\hdelta(q\cdot e)\,\frac{\mathcal D_{7}^{-a_{7}}\mathcal D_{8}^{-a_{8}}\mathcal D_{9}^{-a_{9}}\mathcal D_{10}^{-a_{10}}\mathcal D_{11}^{-a_{11}}\mathcal D_{12}^{-a_{12}}\mathcal D_{13}^{-a_{13}}\mathcal D_{14}^{-a_{14}}}{\mathcal D_{1}^{a_{1}}\mathcal D_{2}^{a_{2}}\mathcal D_{3}^{a_{3}}\mathcal D_{4}^{a_{4}}\mathcal D_{5}^{a_{5}}\mathcal D_{6}^{a_{6}}}\,,
\label{eq:topo-RR}
\end{equation}
where
\vspace{-3pt}\begin{align*}
\mathcal D_{1}&=Q^2,&\mathcal D_{2}&=\ell_1^2,&\mathcal D_{3}&=\ell_2^2,&\mathcal D_{4}&=(\ell_1-\ell_2)^2,\\
\mathcal D_{5}&=\ell_1^2-2\Omega\,\ell_1\cdot n,&\mathcal D_{6}&=\ell_2^2-2\Omega\,\ell_2\cdot n;\\[3pt]
\mathcal D_{7}&=\ell_1\cdot q,&\mathcal D_{8}&=\ell_2\cdot q,&\mathcal D_{9}&=q\cdot n,&\mathcal D_{10}&=e\cdot \ell_1,\\
\mathcal D_{11}&=i\,\ell_1\cdot b,&\mathcal D_{12}&=e\cdot \ell_2,&\mathcal D_{13}&=i\,\ell_2\cdot b,&\mathcal D_{14}&=i\,q\cdot b.
\end{align*}
The top topologies are $\{1,2,3,4,6\}$ and $\{1,3,4,5,6\}$.
After IBP reduction, we find six master integrals lying in the three sectors shown in Fig.~\ref{fig:RR-masters}, two per sector. The only line carrying $q$ is $\mathcal D_1$, so each master integral factorizes into the Fourier transform of a power of $Q^2$, which integrates to a Bessel function, and a two-loop radiation integral independent of $q$. We evaluate them by direct integration.

\begin{figure}[t!]
\centering
\includegraphics[scale=0.8]{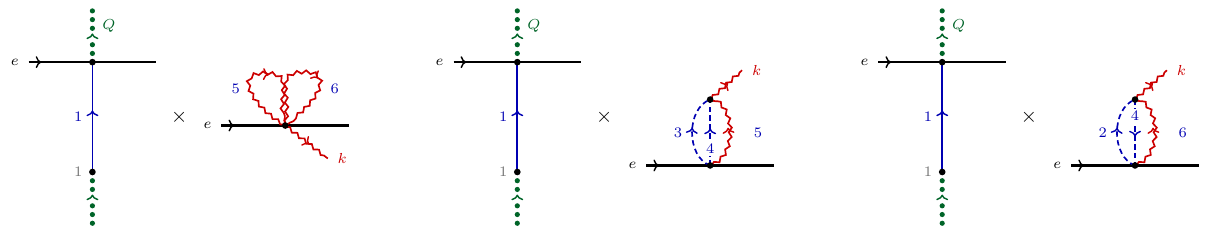}
\caption{Sectors of the RR master integrals, following the conventions of Figures~\ref{fig:worldline-regions} and~\ref{fig:topo-2L}.}
\label{fig:RR-masters}
\end{figure}

\paragraph{One-loop integral topologies} At one loop we find two topologies: P and R.
\begin{figure}[!t]
\centering
\includegraphics[scale=0.8]{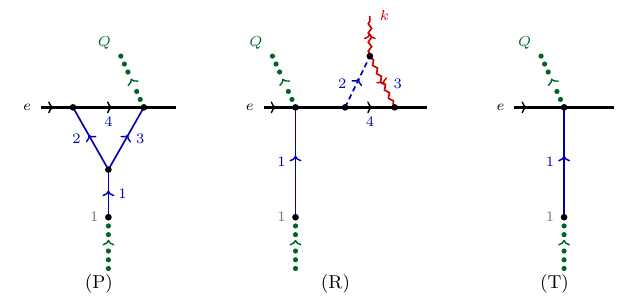}
\caption{Topologies of the P region, Eq.~\eqref{eq:topo-P} (left), the R region, Eq.~\eqref{eq:topo-R} (middle), and tree level, Eq.~\eqref{eq:topo-T} (right), following the conventions of Figures~\ref{fig:worldline-regions},~\ref{fig:topo-2L}. }
\label{fig:topo-P}
\end{figure}

In the P region the integral family, shown in Fig.~\ref{fig:topo-P} (left), reads
\begin{equation}
I^{\rm P}_{a_1,\dots,a_{8}}=\int_{q,\ell}e^{iq\cdot b}\,\hdelta(q\cdot e)\,\frac{\mathcal D_{5}^{-a_{5}}\mathcal D_{6}^{-a_{6}}\mathcal D_{7}^{-a_{7}}\mathcal D_{8}^{-a_{8}}}{\mathcal D_{1}^{a_{1}}\mathcal D_{2}^{a_{2}}\mathcal D_{3}^{a_{3}}\mathcal D_{4}^{a_{4}}}\,,
\label{eq:topo-P}
\end{equation}
where
\vspace{-3pt}\begin{align*}
\mathcal D_{1}&=Q^2,&\mathcal D_{2}&=\ell^2,&\mathcal D_{3}&=(\ell-Q)^2,&\mathcal D_{4}&=e\cdot \ell-i0;\\[3pt]
\mathcal D_{5}&=q\cdot n,&\mathcal D_{6}&=\ell\cdot n,&\mathcal D_{7}&=i\,\ell\cdot b,&\mathcal D_{8}&=i\,q\cdot b.
\end{align*}
After IBP reduction, we find six master integrals lying in the sectors $\{2,3\}$, $\{2,3,4\}$ and $\{1,3,4\}$, two per sector. They are evaluated by direct integration.

\medskip\noindent In the R region the integral family, shown in Fig.~\ref{fig:topo-P} (middle), reads
\begin{equation}
I^{\rm R}_{a_1,\dots,a_{8}}=\int_{q,\ell}e^{iq\cdot b}\,\hdelta(q\cdot e)\,\frac{\mathcal D_{5}^{-a_{5}}\mathcal D_{6}^{-a_{6}}\mathcal D_{7}^{-a_{7}}\mathcal D_{8}^{-a_{8}}}{\mathcal D_{1}^{a_{1}}\mathcal D_{2}^{a_{2}}\mathcal D_{3}^{a_{3}}\mathcal D_{4}^{a_{4}}}\,,
\label{eq:topo-R}
\end{equation}
where
\vspace{-3pt}\begin{align}
\mathcal D_{1}&=Q^2,&\mathcal D_{2}&=\ell^2,&\mathcal D_{3}&=\ell^2-2\Omega\,\ell\cdot n,&\mathcal D_{4}&=e\cdot \ell-i0;\\[3pt]
\mathcal D_{5}&=q\cdot n,&\mathcal D_{6}&=\ell\cdot q,&\mathcal D_{7}&=i\,\ell\cdot b,&\mathcal D_{8}&=i\,q\cdot b.
\end{align}
After IBP reduction, we find four master integrals lying in the sectors $\{1,3\}$ and $\{1,3,4\}$, two per sector. Each factorizes into the Fourier transform of a power of $Q^2$, and a radiation integral independent of $q$.

\paragraph{Tree-level integral topologies} At tree level we find one topology, shown in the rightmost diagram in Fig.~\ref{fig:topo-P},
\begin{equation}
I^{\rm T}_{a_1,a_2,a_3}=\int_{q}e^{iq\cdot b}\,\hdelta(q\cdot e)\,
\frac{\mathcal D_2^{-a_2}\mathcal D_3^{-a_3}}{\mathcal D_1^{a_1}}\,,\qquad \mathcal D_1=Q^2\,,\quad
\mathcal D_2=q\cdot n\,,\quad \mathcal D_3=i\,q\cdot b\,.
\label{eq:topo-T}
\end{equation}
The two masters are Bessel functions.
}

\end{document}